\documentclass[%
reprint,
 amsmath,amssymb,
 aps,
prb,
]{revtex4-2}

\usepackage{graphicx}
\usepackage{dcolumn}
\usepackage{bm}
\usepackage{upgreek}

\newif\ifshowfixme
\showfixmetrue
\usepackage{xcolor}
\definecolor{deepred}{rgb}{0.8,0.2,0.2}

\begin{document}

\preprint{APS/123-QED}

\title{Fast numerical methods for solving the Usadel equation}

\author{Reed A. Foster}
\email{reedf@mit.edu}
\author{Alejandro Simon}
\author{Surya Dinesh}
\author{Emma Batson}
\author{Aron Fiore}
\author{Karl K. Berggren}

\affiliation{Department of Electrical Engineering and Computer Science\\
            77 Massachusetts Avenue, Cambridge, MA 02139, USA}

\date{\today}

\begin{abstract}
The Usadel equation provides a microscopic description of superconductivity in diffusive systems and can be used to model a variety of superconducting devices.
However, analytical solutions do not exist outside of the thin-film limit.
In this work, we demonstrate three techniques that improve the runtime and accuracy of self-consistent numerical solutions to the Usadel equation.
The first technique uses a preconditioned Newton-Krylov method to solve both the diffusion and self-consistency equations simultaneously instead of the conventional fixed-point iteration scheme.
For the second technique, we discretize the spatial dimension with a sparse spectral method based on the family of ultraspherical polynomials.
Finally, instead of truncating the infinite Matsubara sum in the self-consistency equation, we approximate it with an exponentially-convergent quadrature rule derived from discrete orthogonal polynomials.
When combined, these three techniques can improve solver runtime by two orders of magnitude or more compared to techniques conventionally used in the literature.
The predictions of the model are compared with experimental data for temperature-dependent switching currents in superconducting nanowires and critical temperature of NSN trilayers.
\end{abstract}

\maketitle


\section{Introduction}
The Usadel equation models the diffusion of quasiparticles and superconducting correlations in a dirty superconductor where the mean free path of electrons is much shorter than the superconducting coherence length ($\ell \ll \xi_c$) \cite{usadel_generalized_1970}.
In addition to a diffusion equation, a self-consistency equation relating the anomalous Green's function and order parameter is required.
On the imaginary frequency axis, these two equations (collectively referred to as the Usadel equation) can be written as \cite{usadel_generalized_1970, Kogan_1985}:
\begin{subequations}
\label{eqn:usadel}
\begin{eqnarray}
    \label{eqn:usadel_diff}
    \hbar D\partial\cdot(G\partial F-F\partial G)+2\Delta G-2\hbar\omega_nF = 0\\
    \label{eqn:usadel_sc}
    \Delta\ln\left(\frac{T}{T_c}\right) + 2\pi k_BT\sum_{\omega_n>0}^{\infty}\left(\frac{\Delta}{\hbar\omega_n} - F\right) = 0,
\end{eqnarray}
\end{subequations}
where $\Delta=|\Delta(\mathbf{r})|e^{i\varphi(\mathbf{r})}$ is the order parameter with phase $\varphi(\mathbf{r})$, $G=G(\mathbf{r},i\omega_n)$ is the normal Green's function, and $F=|F(\mathbf{r},i\omega_n)|e^{i\chi(\mathbf{r},i\omega_n)}$ is the anomalous Green's function with phase $\chi(\mathbf{r},i\omega_n)$.
In general, the order parameter and Green's function phases are not equal: $\varphi \neq \chi$ \cite{osin_superconducting_2021}.
$G$ and $F$ satisfy the normalization condition $G^2 + FF^* = 1$.
The temperature is $T$ and $\omega_n = \pi T(2n+1)k_B/\hbar$ are the fermionic Matsubara frequencies \cite{a_a_abrikosov_methods_1963}.
The material's electron diffusivity is $D$ and its unproximitized critical temperature is $T_c$.
When acting on $G$, the covariant derivative $\partial$ is just $\partial = \nabla$, and when acting on $F$ it is $\partial = \nabla - (2\pi i/\Phi_0)\mathbf{A}$ \cite{Kita_2015}.

When supplemented with the appropriate boundary conditions, the Usadel equation can be used for predicting key parameters of a variety of superconducting devices, particularly those comprised of multiple superconducting and/or normal metal layers.
For example, one can use the Usadel equation to engineer the $T_c$ of bilayer transition edge sensors \cite{Martinis_Hilton_Irwin_Wollman_2000, Zhao_Goldie_Thomas_Withington_2018}, predict the quality factor and resonance frequency shift of superconducting resonators under high drive powers or current bias \cite{Zhao_2022,Sypkens_2024,Hu_Martin_Nicaise_Boussaha_Chaumont_Piat_Pham_Bonifacio_2024}, or model the superconducting diode effect observed in superconducting-normal bilayers under an applied magnetic field \cite{Levichev_Pashenkin_Gusev_Vodolazov_2023}.

\begin{figure*}[htbp]
  \centering
  \includegraphics{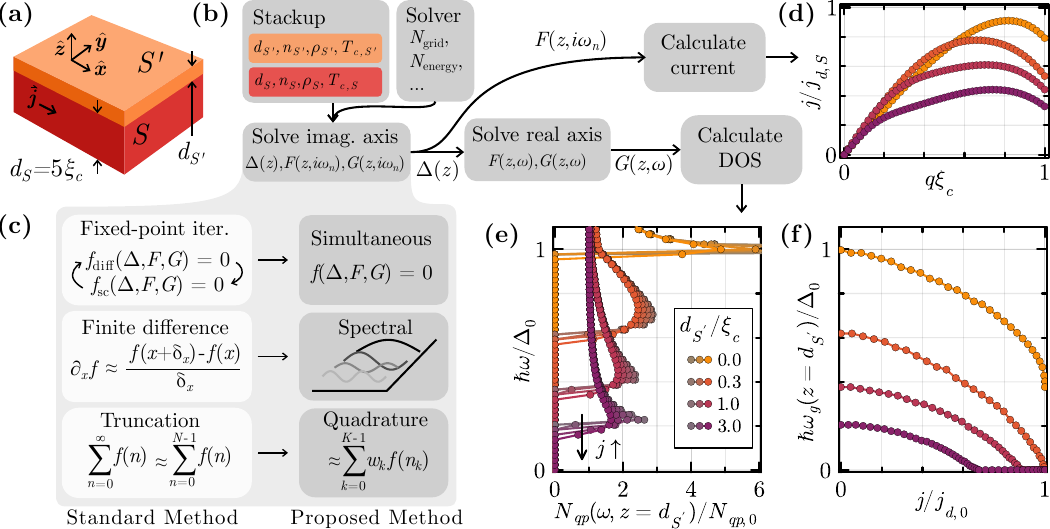}
  \caption{
    Engineering gapless superconductivity in a superconductor-superconductor (SS$^{\prime}$) bilayer.
    (a) Schematic of bilayer stackup, illustrating S and S$^{\prime}$ layers. Current flows parallel to the interface in the $xy$ plane, and the Usadel equation is solved along the $z$ axis. The thickness of the S layer is $5\,\xi_c$ (with $\xi_c$ being the coherence length of the S layer), and the thickness of the S$^{\prime}$ layer is varied.
    (b) Flowchart of solver operation. The user inputs a stackup of one or more materials, as well as configurations for the solver discretization.
    The solver obtains a self-consistent solution on the imaginary frequency axis, and then if desired, computes real-axis solutions using the self-consistent solution for the order parameter.
    (c) Illustration of standard and proposed methods for computing self-consistent solutions to the Usadel equation on the imaginary frequency axis.
    (d) Current-momentum relation for different thicknesses of S$^{\prime}$ layer.
    The $T_c$, resistivity, and carrier density of the $S'$ layer are $T_{c,S'}=0.2\,T_{c,S}$, $\rho_{S'}=0.1\,\rho_S$, and $n_{S'}=4\,n_S$, and the reduced temperature is $T=0.1\,T_{c,S}$.
    The S and S$^{\prime}$ layers are assumed to be in perfect contact ($Z = 0$); scattering of the electron wavefunction at the interface is only due to Andreev reflections and the Fermi velocity mismatch.
    $q = \nabla\chi - \frac{2\pi i}{\Phi_0}\mathbf{A}$ is the superfluid momentum due to phase gradients or external fields and has units of inverse length. Note that the
    depairing current density decreases with increasing thickness of the S$^{\prime}$ layer.
    (e) Quasiparticle density of states on the top surface of the bilayer for different thicknesses of the S$^{\prime}$ layer. Softening of the gap edge can be observed as the current is increased. Peaking of the density of states near the gap edge is most pronounced for $d_{S^{\prime}} = 3\,\xi_c$ and $d_{S^{\prime}} = 0$ (bulk); in both cases the proximity effect is weak (or non-existent) at the top surface so the superconducting properties resemble (or match) those of the bulk material.
    (f) Gap in the quasiparticle density of states $\omega_g$ on the top surface of the bilayer $z=d_{S'}$ as a function of bias current.
    The current is normalized to the depairing current of each structure, and the gap energy is normalized to the equilibrium gap of the S layer $\Delta_0$.
    Note that when the S$^{\prime}$ layer thickness is zero, the maximal suppression achieved is $\hbar\omega_g\approx\Delta_0/3$, consistent with the result for bulk depairing from suppression of the order parameter due to Maki \cite{maki_persistent_1963}.
  }
  \label{fig:introfig}
\end{figure*}

A schematic of such a bilayer device is shown in Fig.\ \ref{fig:introfig}a.
For a bilayer, the translational symmetry in the $xy$ plane allows computation of 1-dimensional solutions along the $z$ axis.
Even in 1D, the Usadel equation does not have analytical solutions, aside from limiting cases of structures with dimensions much smaller than the coherence length ($d \ll \xi_c$).
Thus, for the general case, a numerical approach must be taken.
In Fig.\ \ref{fig:introfig}b, a flowchart of a typical process for modeling properties of superconducting devices with the Usadel equation is shown.
First, the material properties, dimensions of the bilayer, and solver options are used to compute self-consistent solutions to the Usadel equation on the imaginary frequency axis.
From imaginary-frequency quantities such as $F(z,i\omega_n)$, one can determine energy-integrated quantities, like the total supercurrent.
Next, the self-consistent order parameter $\Delta(z)$ is used to determine real-frequency quantities like $G(z,\omega)$ that can be used to calculate energy-dependent information, for example the quasiparticle density of states.

There are many published works that develop numerical solvers for the Usadel equation, however recent works in spectral methods \cite{Olver_Townsend_2013} and number theory \cite{Monien_2009, Monien_2016} present an opportunity to obtain a substantial improvement over conventional numerical solvers.
These developments motivate an in-depth study of the accuracy and speed of techniques that are conventionally used in the literature for solving the Usadel equation to understand their potential shortcomings.
Faster solutions to the Usadel equation are particularly attractive for situations where the equation is solved many times, such as in an optimization loop, or as a self-consistency constraint for transient simulation of systems that evolve in time.

In this work, we provide a detailed comparison of the numerical performance of three complementary techniques (see Fig.\ \ref{fig:introfig}c) that improve runtime by at least two orders of magnitude compared with existing methods typically used in the literature for solving the Usadel equation.
First, the diffusion and self-consistency equations are conventionally solved with an iteration scheme where $G$ and $F$ are solved for while holding $\Delta$ fixed, and then $\Delta$ is updated based on the self-consistency equation (holding $G$ and $F$ fixed).
This is achieved either by using a fixed point iteration \cite{Khapaev_Kupriyanov_2024}, some convergence-accelerated variant \cite{khapaev_modeling_2020, Bosboom_Vegt_Kupriyanov_Golubov_2021}, or a nested Newton method \cite{Virtanen_2024}, all of which are slower than solving the entire system of equations simultaneously.
By solving both equations simultaneously with a Newton-Krylov method, the solver achieves nearly an order of magnitude improvement in runtime for a relative error better than $10^{-4}$.
Second, the spatial derivatives are usually discretized with finite difference \cite{Khapaev_Kupriyanov_2024, Vodolazov_2023,Vodolazov_Pestov_Vdovichev_Levichev_Ustavshikov_Aladyshkin_Putilov_Yunin_El’kina_Bukharov_Klushin_2018} or finite element methods \cite{khapaev_modeling_2020, Bosboom_Vegt_Kupriyanov_Golubov_2021, amundsen_general_2016,stolyarov_expansion_2018}, which require a large number of points to accurately resolve sharp gradients, increasing memory usage and slowing down the simulation.
By using an ultraspherical spectral method \cite{Olver_Townsend_2013}, we are able to gain a factor of two improvement in runtime for relative error better than $10^{-4}$.
Third, the infinite Matsubara sum in the self-consistency equation is typically evaluated by directly summing terms up to some cutoff \cite{Vodolazov_Pestov_Vdovichev_Levichev_Ustavshikov_Aladyshkin_Putilov_Yunin_El’kina_Bukharov_Klushin_2018,Bosboom_Vegt_Kupriyanov_Golubov_2021,khapaev_modeling_2020}, which incurs a large truncation error and necessitates a large number of terms, particularly at lower temperatures. Some solvers in quasiclassical theory use more advanced techniques based on quadrature rules \cite{Virtanen_2024} or sparse sampling \cite{kogler_isome_2025, Lucrezi_Ferreira_Hajinazar_Mori_Paudyal_Margine_Heil_2024, shinaoka_compressing_2017} that reduce memory requirements and improve solver speed and accuracy at the same time.
We extend these methods by implementing a more general discrete quadrature rule from Monien \cite{Monien_2016} that accurately captures the behavior of the quasiclassical Matsubara sum.
Compared with the naive approach, our implementation is two orders of magnitude faster for a relative error below $10^{-4}$, and compared with other quadrature rules or sparse sampling techniques, the solver obtains a factor of two or more improvement in runtime for relative error below $10^{-4}$.

Combining these methods allows for fast exploration of the design spaces for bilayer and multilayer superconducting structures.
When combining all three methods, our solver is more than two orders of magnitude faster than a solver using the standard methods in the literature at a relative error below $10^{-4}$.
Furthermore, the asymptotic performance of the methods used by our solver is substantially better, with nearly five orders of magnitude improvement in runtime at a relative error below $10^{-6}$.

\section{Model}

The methods presented in this work are used to compute solutions to \eqref{eqn:usadel} for multilayer stacks in a single spatial dimension (i.e. considering an infinite sheet of material extending in the plane normal to the simulation domain).
The temperature is assumed to be uniform throughout the entire structure, and the material properties such as electron diffusivity and unproximitized critical temperature are assumed to be piecewise constant.
For a single spatial dimension, one can take $\mathbf{A} = 0$ through a gauge transformation that encodes the effect of the magnetic field into the phase \cite{osin_superconducting_2021}, so the covariant derivative is $\partial = \nabla$ everywhere.
In addition, we assume all superconducting electrodes are equipotential (i.e. neglecting any non-equilibrium Josephson effects), so we do not need to treat the full Nambu-Keldysh space but instead can just solve for either the retarded or advanced Green's function in the Nambu space \cite{Belzig_Wilhelm_Bruder_Schön_Zaikin_1999}.
Furthermore, we only consider the case of spin singlet coupling and ignore paramagnetic effects so we can take $G_{\alpha\beta}=\delta_{\alpha\beta}G$, reducing the $2 \times 2$ Nambu matrix equation to a scalar equation. That is, $G$ and $F$ are scalars throughout this work \cite{schopohl_transformation_1998}.

Equation \eqref{eqn:usadel} is supplemented with Tanaka-Nazarov boundary conditions \cite{nazarov_circuit_1994, tanaka_theory_2022}, a generalization of the commonly-used Kupriyanov-Lukichev boundary conditions \cite{Kupriyanov_Lukichev_1988} that are valid for interfaces with arbitrary transparency.
Eqs.
\eqref{eqn:tn_conservation} and \eqref{eqn:tn_transparency} are the Tanaka-Nazarov boundary conditions for spin singlet pairing:
\begin{subequations}
\label{eqn:tn}
\begin{align}
\begin{split}
    \label{eqn:tn_conservation}
    &\sigma_1(G_1\hat{\mathbf{n}}\cdot\nabla F_1 - F_1\hat{\mathbf{n}}\cdot\nabla G_1) \\
    &- \sigma_2(G_2\hat{\mathbf{n}}\cdot\nabla F_2 - F_2\hat{\mathbf{n}}\cdot\nabla G_2)  = 0\\
\end{split}
\\
\begin{split}
    \label{eqn:tn_transparency}
    &\xi_c\gamma_B(G_1\hat{\mathbf{n}}\cdot\nabla F_1-F_1\hat{\mathbf{n}}\cdot\nabla G_1) + \langle I(\phi)\rangle = 0,
\end{split}
\end{align}
\end{subequations}
where $\hat{\mathbf{n}}$ is the unit vector normal to the interface, $\sigma_j$ is the normal-state conductivity of the $j$th layer, $\gamma_B = 8\pi\sigma_1/(k_{F1}^2G_q\xi_c)$ is a unitless quantity proportional to the resistance per unit area of the boundary \cite{Tagirov_García_2007, eschrig_general_2015}, $k_F$ is the magnitude of the Fermi wavevector, $G_q=2e^2/h$ is the conductance quantum, and $\xi_c = \sqrt{\hbar D/k_B T_c}$ is the superconducting coherence length.
The quantities $G_j$ and $F_j$ are taken to be the limiting values of the normal and anomalous Green's functions approaching the interface from the side of the $j$th layer.
Here, and throughout the text, the subscript $j$ refers to the $j$th layer of a multilayer stack of materials.
Equation \eqref{eqn:tn_conservation} enforces conservation of current density on either side of the interface, and \eqref{eqn:tn_transparency} models the amount of current that flows through a partially-transparent interface \cite{Tagirov_García_2007}.

 Angle brackets $\langle\dots\rangle$ denote a weighted average over incident angle $\phi$:
\begin{equation}
    \langle I(\phi) \rangle = \int_{-\pi/2}^{\pi/2}d\phi\cos\phi I(\phi).
\end{equation}

The ``matrix'' current $I(\phi)$ is given by \cite{nazarov_circuit_1994, tanaka_theory_2004, eschrig_general_2015}:
\begin{equation}
    \label{eqn:tn_i}
    I(\phi) = \frac{2T(\phi)(2F_1G_2-2F_2G_1)}{4+T(\phi)(2G_1G_2+F_1F_2^*+F_1^*F_2 - 2)},
\end{equation}
where the angular dependence of the boundary transparency is characterized by $T(\phi)$.
$T(\phi)$ incorporates the effect of Fermi velocity mismatch and (optionally) a scattering potential $U$ given by the model of Zaitsev (see equation 37 of \cite{Zaitsev_1984}).
In this model, the electron wavefunction is incident on a step plus delta potential, which results in the following form for $T(\phi)$:
\begin{equation}
\label{eqn:zaitsev_T}
T(\phi_1,\phi_2) = \frac{v_{F1}v_{F2}\cos\phi_1\cos\phi_2}{(U_0/\hbar)^2+(v_{F1}\cos\phi_1+v_{F2}\cos\phi_2)^2/4},
\end{equation}
where $\phi_1$ and $\phi_2$ are the incident angles on either side of the barrier and are related by conservation of momentum: $v_{F1}\sin\phi_1=v_{F2}\sin\phi_2$ (we assume identical electron effective mass in both materials).
Note that the angular dependence of $T(\phi_1,\phi_2)$ is unchanged with respect to the interchange $\phi_1\leftrightarrow\phi_2$, so we can take (without loss of generality) $v_{F1}<v_{F2}$ and perform the angular average over $\phi=\phi_1$.
The delta potential $U(z)=U_0\delta(z)$ allows modeling of non-specular interfaces, e.g. due to impurities or a thin insulating barrier \cite{blonder_transition_1982}.
$U_0 = 0$ corresponds to a perfect contact with no barrier, while $U_0 \to \infty$ models a tunneling barrier and \eqref{eqn:tn_transparency} reduces to the Kupriyanov-Lukichev limit: $\langle I(\phi)\rangle \to (4/U_0^2)(F_1G_2-F_2G_1)$ \cite{kokkeler_full_2025}.
We can write $U_0$ in terms of the unitless parameter $Z = U_0/(\hbar\sqrt{v_{F1}v_{F2}})$ \cite{blonder_transition_1982}.
Note that $F$ and $G$ are already isotropized according to the dirty limit assumption for the Usadel equation, therefore they only serve to weight the contribution of $T(\phi)$ to the integral; they do not have any $\phi$ dependence.

Boundary conditions at the vacuum interfaces are enforced with homogeneous Neumann conditions on the Green's functions.
That is:
\begin{equation}
        \hat{\mathbf{n}} \cdot \nabla G = \hat{\mathbf{n}} \cdot \nabla F = 0.
\end{equation}

The electrical current density $j = j(\mathbf{r})$ can be computed as
\begin{align}
    j = 2i \pi k_BT|e|N(0)D\sum_{\omega_n>0}^{\infty}F\partial F^* -F^*\partial F.
\end{align}
When current flows normal to the interface between layers, the self-consistency Eq. \eqref{eqn:usadel_sc} guarantees current conservation, so for a 1D model, it is sufficient to compute the current at just one point in space \cite{osin_superconducting_2021}.
For a structure where current flows in-plane with the interfaces between layers, the current density varies as a function of $\hat{\mathbf{n}}\cdot\mathbf{r}$, so to obtain the total current flowing through the structure, one must integrate over $\hat{\mathbf{n}}\cdot\mathbf{r}$.

We use the trigonometric parameterization for \eqref{eqn:usadel} and \eqref{eqn:tn}, which automatically satisfies the normalization condition $G^2 + FF^* = 1$.
In the trigonometric parameterization, the quasiclassical normal and anomalous Green's functions are $G=\cos\Theta(z,i\omega_n)$ and $F=e^{i\chi(z,i\omega_n)}\sin\Theta(z,i\omega_n)$ respectively, with real-valued pairing angle $\Theta(z,i\omega_n)$ and phase $\chi(z,i\omega_n)$ \cite{Belzig_Wilhelm_Bruder_Schön_Zaikin_1999}.
In the case of current flowing in-plane with the interface, the phases $\chi$ and $\varphi$ are uniform across the structure (by current conservation), so without loss of generality, we take $\chi=\varphi=0$.
We can still incorporate the effects of pair-breaking due to the in-plane current by introducing the term $D(\partial_x\chi)^2\cos\Theta\sin\Theta$ where $\partial_x\chi$ is the phase gradient parallel to the interface (normal to the simulation axis $z$) \cite{Vodolazov_2023}.
Appendix \ref{app:theta_parameterization} summarizes the trigonometric parameterization of the equations.

The trigonometric parameterization is just one option; the more recently developed Riccati parameterization used for the anisotropic Eilenberger equation \cite{schopohl_quasiparticle_1995, schopohl_transformation_1998} can also be used for the Usadel equation \cite{jacobsen_critical_2015}, and provides a convenient representation of the spin degree of freedom \cite{eschrig_singlet-triplet_2004}.
When solving on the real-frequency axis, the Riccati parameterization has improved numerical performance over the trigonometric parameterization.
This is because it allows representation of an infinite range $G,|F|\in[0,\infty)$ with a finite range of parameter values $|\gamma|\in[0,1]$ \cite{jacobsen_critical_2015}.
However, on the imaginary axis, the Green's functions $F$ and $G$ are already bounded on $[-1,1]$, so there is no longer a benefit of using the Riccati parameterization.
Therefore, because we are not interested in modeling spin effects in this work and the self-consistent solutions are computed on the imaginary axis, the trigonometric parameterization is sufficient for our use.

The real-frequency Green's functions $F(z,\omega)$ and $G(z,\omega)$ can be recovered by taking $\omega_n \rightarrow -i\omega$ in \eqref{eqn:usadel_diff} and solving with a known spatial dependence of $\Delta(z)$ that was previously obtained by solving self-consistently on the imaginary-frequency axis \cite{Vodolazov_Pestov_Vdovichev_Levichev_Ustavshikov_Aladyshkin_Putilov_Yunin_El’kina_Bukharov_Klushin_2018}.
Note that the procedure for computing the self-consistent solution for $\Delta(z)$ is substantially more demanding than computing the real-frequency quantities from a known $\Delta(z)$.
With the real-frequency Green's functions, one can derive quantities such as the density of states.

\section{Numerical Methods}

In this work, we evaluated the three techniques to improve solver speed and compare them with techniques typically used in the literature.
First, we compared simultaneous solution of \eqref{eqn:usadel_diff} and \eqref{eqn:usadel_sc}  using a preconditioned Newton-Krylov method with a nested Newton method and fixed point iteration.
Second, we compared an ultraspherical spectral method with finite difference for approximating the continuous spatial derivatives.
Finally, we benchmarked four different approaches for approximating the infinite Matsubara sum in \eqref{eqn:usadel_sc}, including the conventional approach of truncating the sum.

Before solving, the equations were nondimensionalized from SI to units defined by the properties of the layer with the greatest $T_c$: $\xi_c$ for length, $T_c$ for temperature, and $k_BT_c$ for energy.
This is important for the iterative solver to accurately enforce convergence criteria based on the relative change in the unknown vector; if the order of magnitude of $F$, $G$, and $\Delta$ were very different, then only the largest of them would dictate convergence below the specified error threshold.

\subsection{Simultaneous solve, initial guesses, and preconditioning}

To the best of our knowledge, all prior literature uses some form of self-consistent iteration scheme: alternating between holding the order parameter fixed while solving the diffusion equation under the boundary conditions for the Green's functions, then solving the self-consistency equation for the order parameter using the solution for the Green's functions from the previous step \cite{Vodolazov_Pestov_Vdovichev_Levichev_Ustavshikov_Aladyshkin_Putilov_Yunin_El’kina_Bukharov_Klushin_2018, Vodolazov_2023, Kokkeler_2021, Bosboom_Vegt_Kupriyanov_Golubov_2021, Sypkens_2024,Colletta_Johny_Collins_Casaburi_Weides_2024, Khapaev_Kupriyanov_2024}.
This is most often implemented with a Picard fixed-point iteration; however, another method \cite{Virtanen_2024}, which we will call a nested Newton method, is slightly faster.
In the nested Newton method, an exterior Newton iteration solves the self-consistency equation, and for each evaluation of the self-consistency condition, an inner Newton iteration solves the diffusion equation and boundary conditions using the current guess for the order parameter from the outer iteration \cite{Virtanen_2024}.
As we observed in this work, this nested Newton method is faster than the Picard iteration, but does not take full advantage of the Newton method and falls short of the performance of a simultaneous solve with a single Newton iteration loop.
An advantage of fixed-point iteration over a simultaneous solve is its ability to converge for a variety of initial guesses.
However, a simultaneous solve can reduce the number of Newton iterations by several orders of magnitude, and thus provides a dramatic improvement in runtime.
Note that a nonlinear solver (e.g. Newton method) is still necessary for \eqref{eqn:usadel_diff} and \eqref{eqn:tn}, even when using a fixed-point iteration scheme, and so from an implementation perspective, the simultaneous solve is only more difficult in that it requires a reasonable initial guess.

The solver uses a Newton-Krylov method to solve the coupled equations, similar to \cite{Qin_Xu_2024}.
However, instead of constructing a Jacobian operator analytically from \eqref{eqn:usadel} and \eqref{eqn:tn}, the solver uses a matrix-free method \cite{knoll_jacobianfree_2004}, taking a finite-difference approximation for the Jacobian-vector product in the linear solve step.
When working with the ultraspherical spectral method (as compared to finite difference), the computational complexity of the matrix-free method remains quasilinear in input size, whereas an exact Newton method would have quadratic complexity at best due to poor sparsity of the Jacobian arising from the nonlinear terms in the diffusion equation \eqref{eqn:usadel_diff}.
The tradeoff between matrix-free and exact Newton methods is not relevant for the finite-difference spatial discretization, since its Jacobian is always sparse.
Other differences between the ultraspherical spectral method and finite difference method will be discussed in Section \ref{sec:us_disc}.
For a sufficiently small finite-difference step size, the matrix-free Newton method still exhibits the same quadratic convergence as an exact Newton method does (that is, the relative error decreases by about two orders of magnitude for each Newton iteration).

To assist with convergence, the solver uses a left-preconditioning scheme based on an approximate analytical Jacobian for \eqref{eqn:usadel} and \eqref{eqn:tn}.
Compared with the fixed point iteration method, a preconditioner is critical for the simultaneous solve since the combined system of equations is much more ill-conditioned than either the diffusion equation (plus boundary conditions) or self-consistency equation alone.
This preconditioner $\tilde J$ and its $LU$ factors are computed once for each temperature and can be applied repeatedly to the Jacobian-vector product $J_fv$ by solving the system $\tilde Jx = J_fv$ for $x$.
When constructing the preconditioner, we neglect the contribution of $\Delta$ on the diffusion Eq. \eqref{eqn:usadel_diff}.
In this way, we can maintain a very high level of sparsity of the $LU$ factors of the approximate Jacobian, allowing us to apply the preconditioner in linear time.
This simplification still results in a substantial improvement in condition number, going from $\simeq 10^7$ without preconditioning to $\simeq 10^1$ after preconditioning for a system size around $1000\times1000$.

For an initial guess, our solver automatically sets at the center of each layer $\Delta$, $F$, and $G$ according to their bulk values predicted by the BCS theory.
For each interface, the solution is assumed to vary linearly from the bulk value to some interfacial value within $\xi_c$ of the interface, which gives a first-order approximation of the gradient of the Green's function at each interface.
Using this gradient approximation, the solver estimates the interfacial solution based on linearized Kupriyanov-Lukichev boundary conditions.
$\Delta$, $F$, and $G$ are then smoothly interpolated between the bulk and interfacial values within each layer using a 2nd-order polynomial in $z$.
For most cases, this initial guess is sufficient to converge to a solution.
However, sometimes when solving for non-zero phase gradient $\nabla\chi$, the initial guess is sufficiently different from the solution that the solver does not converge.
To address this, our solver implements source stepping for $\nabla\chi$, starting from $\nabla\chi=0$ and gradually increasing to the requested $\nabla\chi$, refining the step size as needed for convergence.
If necessary, the preconditioner will also be regenerated using the valid solution with $\nabla\chi$ closest to the requested $\nabla\chi$.

\subsection{Ultraspherical discretization}
\label{sec:us_disc}

We evaluated two different methods to discretize the equations in the spatial coordinate: a second-order-accurate finite-difference method typically used in the literature, and a spectral method \cite{Olver_Townsend_2013}.

\begin{figure}
    \centering
    \includegraphics{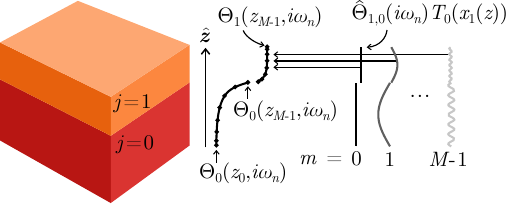}
    \caption{
    Sketch of the spatial discretization of the pairing angle $\Theta(z,i\omega_n)$ for a bilayer.
    The values of the unknown on the grid $\Theta_j(z_m,i\omega_n)$ shown on the left can be decomposed into a weighted sum of basis functions.
    The weighted basis functions are illustrated to the right (offset for clarity), each with coefficient $\hat\Theta_{j,m}(i\omega_n)$.
    For the choice of basis functions in the family of ultraspherical polynomials, techniques based on a fast discrete cosine transform can be used to efficiently go between the two representations of the unknown $\Theta_j(z_m,i\omega_n)$ and $\hat\Theta_{j,m}(i\omega_n)$.
    }
    \label{fig:ultraspherical}
\end{figure}

For the ultraspherical spectral method, the unknowns $\Theta(z,i\omega_n)$, $\chi(z,i\omega_n)$, $\Delta(z)$, and $\varphi(z)$ are approximated on a piecewise grid using Chebyshev nodes of the first kind for each layer.
For each layer $j$, $\Theta_j(z,i\omega_n)$ and $\chi_j(z,i\omega_n)$ are expanded in terms of a truncated Chebyshev series:
\begin{equation}
    \Theta_j(z,i\omega_n)\approx \sum_{m=0}^{M-1}\hat\Theta_{j,m}(i\omega_n)T_m(x_j(z)),
\end{equation}
where $T_m$ is the $m$-th Chebyshev-T polynomial, and the problem spatial coordinate $z$ is mapped to Chebyshev coordinates $x \in [-1,1]$ for each layer $j$ by the transformation $x_j(z)$.
This expansion is shown schematically in Fig.\ \ref{fig:ultraspherical}.

The discrete derivative operators $D_{\lambda}$ are defined for $x\in[-1,1]$ \cite{Olver_Townsend_2013}, so they must be scaled by $(2/d_j)^{\lambda}$ where $d_j$ is the thickness of the $j$-th layer.
Semi-infinite contacts (e.g. for modeling a reservoir) can be treated with the rational Chebyshev functions which map from $z \in [0,\infty)$ to $x\in[-1,1]$ using a nonlinear mapping \cite{boyd_orthogonal_1987}.
Note that for the rational Chebyshev function mapping, the derivative operators must be scaled by a nonlinear, spatially-varying factor using the multiplication operators $M_{\lambda}$ of \cite{Olver_Townsend_2013} instead of $(2/d_j)^{\lambda}$.
See Appendix \ref{app:discretization} for more details on construction of an ultraspherical derivative operator in transformed coordinates.
To evaluate the nonlinear terms in \eqref{eqn:usadel}, a pseudospectral method is used, transforming between basis expansion coefficients (e.g. $\hat\Theta_{j,m}$) and values of the unknown on the grid (e.g. $\Theta_j(z_m)$) with a \texttt{FFTW.jl}-based discrete cosine transform \cite{mason_chebyshev_2002, Frigo_Johnson_2005}.
Because $\Delta(z)$ and $\varphi(z)$ only appear in the nonlinear terms, it is more efficient to store values on the grid $\Delta_m = \Delta(z_m), \varphi_m = \varphi(z_m)$ than coefficients.

For modeling junctions (where current flows normal to the interface), the linear part of the phase in each layer is subtracted out. That is, we substitute $\chi(z) = \tilde\chi(z) + z(\partial_z\chi)$ for $\chi$ and solve for $\tilde\chi$.
This transformation is required for modeling infinite-thickness layers, as the rational Chebyshev functions are bounded for $|z|\to\infty$ \cite{boyd_orthogonal_1987}.
Therefore, to perform an accurate finite basis approximation, the variable $\tilde\chi$ must be bounded as well.
Furthermore, the transformation allows the same preconditioner to be more effective for a wider range of values of $\partial_z\chi$.

\subsection{Monien quadrature: accurate evaluation of the Matsubara sum}

The self-consistency equation \eqref{eqn:usadel_sc} is difficult to accurately approximate due to the properties of the Matsubara sum.
Even though this Matsubara sum has been transformed to be convergent, the convergence of the series is still very slow.
Therefore, many terms (particularly at lower temperatures) must be summed to achieve a reasonable level of accuracy.
Fortunately, $F$ and $G$ are continuous functions on the imaginary frequency axis (i.e. do not only exist for the Matsubara frequencies $\omega_n$ with integer $n$), and in general are analytic in the entire upper (lower) half of the complex plane for retarded (advanced) Green's functions \cite{a_a_abrikosov_methods_1963}.
These properties enable the use of more advanced techniques to approximate this infinite sum with high accuracy.

In this work, we compared four techniques to approximate the infinite Matsubara sum.
The first, simplest technique that is most widely used in the literature is to truncate the infinite sum at some large cutoff.
This truncation scheme is very simple to implement, but requires many terms to converge at lower temperatures.
Another technique, implemented in EPW \cite{ponce_epw_2016}, is exponential pruning of the Matsubara frequencies to allow sampling larger frequencies with fewer terms, achieving similar accuracy to the truncation technique with 30\% fewer Matsubara points \cite{Lucrezi_Ferreira_Hajinazar_Mori_Paudyal_Margine_Heil_2024, lee_electronphonon_2023}.
We slightly modified this exponentially-pruned scheme from the implementation provided in EPW by introducing weighting for larger frequencies to compensate for the removed terms, which should reduce truncation error.
Third, we used the sparse sampling method and provided Julia API for \texttt{SparseIR.jl} to approximate the Matsubara sum as a limit of an imaginary-time quantity $f(\tau\to0^+)$ \cite{shinaoka_compressing_2017, li_sparse_2020, Wallerberger_Badr_Hoshino_Huber_Kakizawa_Koretsune_Nagai_Nogaki_Nomoto_Mori_Otsuki_Ozaki_Plaikner_Sakurai_Vogel_Witt_Yoshimi_Shinaoka_2023}:
\begin{equation}
    2T\lim_{\tau\to0^+}\sum_{\omega_n}\hat f(i\omega_n)e^{-i\omega_n\tau} = \lim_{\tau\to0^+}f(\tau),
\end{equation}
where the scaling factor $2T$ (with $T$ being the temperature) is the convention used for the Fourier series expansion of $f(\tau)$.
The quantity $f(\tau)$ is determined from Matsubara data for the summand $f(\omega_n)=(\Delta/\omega_n)-F(\omega_n)$ in \eqref{eqn:usadel_sc}, where we have dropped the explicit dependence of $F$ and $\Delta$ on the spatial coordinate $z$.
This conversion to imaginary time is performed using the least-squares method implemented in \cite{Wallerberger_Badr_Hoshino_Huber_Kakizawa_Koretsune_Nagai_Nogaki_Nomoto_Mori_Otsuki_Ozaki_Plaikner_Sakurai_Vogel_Witt_Yoshimi_Shinaoka_2023}.
Finally, we implement an exponentially-convergent quadrature scheme based on the work of Monien \cite{Monien_2009,Monien_2016}:
\begin{equation}
\sum_{n>0}^{\infty}f(n)\approx \sum_{j=0}^{J-1}w_jf(x_j).
\end{equation}
The weights $w_j$ and abscissae $x_j$ are computed using discrete orthogonal polynomials generated by the scalar product associated with the moments of the discrete measure $d\mu(z)$:
\begin{equation}
    d\mu(z)=\sum_k\delta\left(\frac{1}{k^b}-z\right)\frac{1}{k^a}dz,
\end{equation}
where $a$ and $b$ can be selected depending on the expected asymptotic behavior of the function $f$ that is being summed.
See Appendix \ref{app:monien} for more details on the derivation of quadrature weights and abscissae.
In our case, the solver selects $a$ to be the smallest integer multiple of $b$ such that $a > 1$, and thus the only free parameter is $b$.
For Matsubara sums in quasiclassical superconductivity, we expect $f(z) =f_0z^2+f_1z^3+O(z^4)$, which implies an optimal choice of $b=1$ ($a=2$).
However, we do not restrict ourselves only to this case.
In this work we use $b=\frac{1}{2}$ (\texttt{monienfrac}), $b=1$ (\texttt{monien}), and $b=2$ (\texttt{monieneven}).
Note that the choice of $b=2$ is equivalent to the method originally introduced by Monien in \cite{Monien_2009} and has been used successfully to solve the Usadel equation \cite{Virtanen_2024}.
It should be noted that there are other families of quadrature rules that can be applied to Matsubara sums of exponential order \cite{Xu_Johnson_2021}; however, the Matsubara sums in the quasiclassical theory of superconductivity (and by extension Usadel) exhibit algebraic convergence order and thus the family of quadrature rules proposed by Monien is most effective.

\subsection{Benchmarking}

\eqref{eqn:usadel} and \eqref{eqn:tn} were solved on a personal computer running Linux with an Intel i5-10400F and 32$\,$GB of RAM. Benchmarks were performed with a single computational thread, and the runtime was taken as a minimum over a series of trials taken with \texttt{BenchmarkTools.jl}.
All benchmarks were computed for the same superconductor-superconductor (SS$^{\prime}$) bilayer with $d_S=5\,\xi_c$, $d_{S'}=2\,\xi_c$, $\sigma_{S}=8\,\sigma_{S'}$, $T_{c,S}=2\,T_{c,S'}$, and $Z = 8.7$.

First, we compared techniques within each category separately: iteration, discretization, and Matsubara sum approximation.
To evaluate the performance of each method, we first computed a reference solution using the simultaneous, ultraspherical, and \texttt{monienfrac} methods with a fine discretization.
Then, for each technique (iteration, discretization, Matsubara sum approximation), we swept the discretization parameter or maximum number of iterations, measuring the runtime and computing the relative error from the reference solution for each level of coarseness.

Next, we compared a solver that used simultaneous, ultraspherical, and \texttt{monien} with a solver that used fixed-point iteration, finite-difference, and truncation.
The reference solution was again computed with a fine discretization using the simultaneous, ultraspherical, and \texttt{monienfrac} methods.

\subsubsection{Iteration method}

For benchmarking all three iteration methods (simultaneous Newton-Krylov, nested Newton, and Picard fixed-point), the ultraspherical spectral method was used for the spatial discretization and \texttt{monienfrac} quadrature for the Matsubara sum, with $N_{\rm grid}=512$ and $N_{\rm energy} = 30$.
The maximum number of iterations was varied to study the runtime-accuracy tradeoff of each method.
For each iteration limit, the runtime was measured over multiple trials, and the error was computed relative to a reference solution computed using the simultaneous method allowed to run until the relative change in the norm of the solution was less than $10^{-9}$.

\subsubsection{Spatial method}

To evaluate the performance of the spatial discretization, we compared the runtime and discretization error of the conventional second-order-accurate finite difference and ultraspherical spectral methods for varying coarseness of the discretization as set by $N_{\rm grid}$.
The Matsubara sum was approximated with the \texttt{monienfrac} quadrature with $N_{\rm energy} = 30$, and both the diffusion and self-consistency equation were solved simultaneously with the Newton-Krylov method, with the stopping criteria of the iteration method being a relative change in the solution smaller than $10^{-9}$.
The discretization error was compared with a reference solution computed with the ultraspherical spectral discretization using $N_\textrm{grid}=2048$.

\subsubsection{Matsubara sum method}

All methods for evaluating the Matsubara sum in the self-consistency equation were compared over various choices of $N_{\rm energy}$ to a reference solution computed using an ultraspherical spatial discretization with $N_{\rm grid}=512$ and with the Matsubara sum evaluated using the \texttt{monienfrac} ($b=\frac{1}{2}$) method with $N_{\rm energy} = 35$.
As with the spatial method benchmarking, the Newton-Krylov method solved both the diffusion and self-consistency equation simultaneously with a stopping criteria of relative change in the solution below $10^{-9}$.
The overhead of precomputing the quadrature weights and abscissae is typically a few milliseconds at most, except for the \texttt{SparseIR.jl} sparse sampling method, which can take almost 100 seconds for high precision.
See Appendix \ref{app:quadrature_precomputation} for a comparison of the setup time for the various Matsubara sum techniques.
Because this precomputation can be amortized over many repeated solves with the same quadrature rule, its runtime is not included in the following analysis.

\begin{figure}
    \centering
    \includegraphics{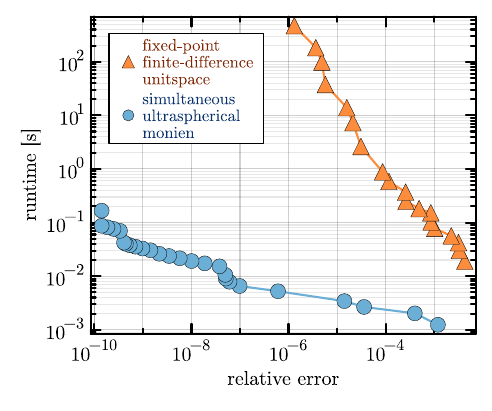}
    \caption{Benchmark results comparing runtime and accuracy of conventional solver with all three techniques applied.
    The conventional methods (fixed-point finite-difference unitspace) are more than two orders of magnitude slower for an accuracy of $10^{-4}$.}
    \label{fig:combined}
\end{figure}

\begin{figure*}
  \centering
  \includegraphics{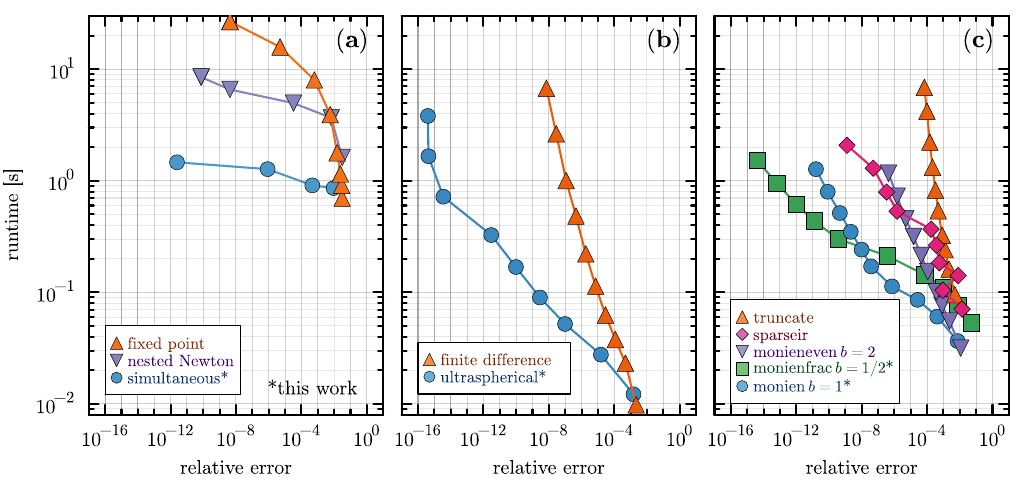}
  \caption{
    Comparison of numerical techniques illustrating runtime versus error relative to a reference solution for an SS$^{\prime}$ bilayer. 
    (a) Simultaneous solution of \eqref{eqn:usadel} and \eqref{eqn:tn} compared with a nested Newton method \cite{Virtanen_2024} and the conventional fixed-point iteration for $N_{\rm grid}=512$ and $N_{\rm energy}=30$. Runtime is compared with relative error for different number of iterations, with the simultaneous Newton solve converging in 5 iterations and the fixed point iteration taking hundreds of iterations.
    (b) Comparison of finite difference and ultraspherical discretization. A reference solution was computed with the ultraspherical discretization and \texttt{monienfrac} quadrature.
    The number of grid points was swept in powers of 2 from $N_{\rm grid}=4$ to $N_{\rm grid} = 1024$ to compare the runtime-accuracy tradeoff.
    For relative error better than $10^{-4}$, the ultraspherical method outperforms the finite difference method.
    (c) Comparison of imaginary axis Matsubara sum techniques. A reference solution was computed with the ultraspherical discretization and \texttt{monienfrac} ($b=\frac{3}{2}$) quadrature. The number of quadrature points was swept from $N_{\rm energy} = 2$ to $N_{\rm energy} = 30$ to compare the runtime-accuracy tradeoff.
    The \texttt{monieneven} quadrature with $b=2$ \cite{Monien_2009,Virtanen_2024} performs comparably to the sparse sampling method.
    Both \texttt{monien} ($b=1$) and \texttt{monienfrac} ($b=\frac{1}{2}$) outperform \texttt{monieneven}, which performed comparably to the sparse sampling method and better than the naive truncation method.
  }
  \label{fig:individual}
\end{figure*}

\section{Results and Discussion}

The results of the benchmark calculations at a reduced temperature of $T/T_c=0.1$ are shown in Figs.\ \ref{fig:combined} and \ref{fig:individual}.
No significant dependence on $q=\nabla\chi$ was observed, so we only report results for $q=0$, with the exception of the combined comparison (Fig.\ \ref{fig:combined}) and the iteration comparison (Fig.\ \ref{fig:individual}a) which both used $q=0.2$ to not give an unfair advantage to the simultaneous method.

When combining all three numerical techniques, the speedup is more than two orders of magnitude for a relative error better than $10^{-4}$, as shown in Fig.\ \ref{fig:combined}.
Alternatively, for the same runtime as the fastest configuration of the conventional solver, the improved method has five orders of magnitude better accuracy.

\subsection{Impact of iteration method}
Figure \ref{fig:individual}a shows the improvement in runtime by simultaneously solving the diffusion and self-consistency equations, as compared with the conventional Picard fixed point iteration and nested Newton method.
The fixed point method is approximately one order of magnitude slower than the simultaneous solve for a relative error around $10^{-4}$ or better.
The nested Newton method has performance in between the two other techniques.
The runtime here is dominated by the setup time to generate the preconditioner and perform the first Newton iteration.
Successive Newton iterations are much faster; the runtime for the simultaneous solve increases by about 60\% when increasing the number of Newton iterations from one to five.

\subsection{Impact of spatial discretization method}
Figure \ref{fig:individual}b shows the runtime-accuracy tradeoff for the finite-difference and ultraspherical methods.
With the exception of low accuracy solutions (e.g. relative error worse than $10^{-3}$), the ultraspherical method outperforms the finite difference method.
For higher accuracy (e.g. relative error of $10^{-6}$ or better), the ultraspherical method is an order of magnitude faster.
In addition to having a faster runtime, the memory overhead of the ultraspherical method is lower than that of the finite difference method.
For a relative error better than $10^{-8}$, the finite difference method performs an order of magnitude more memory allocations than the spectral method.
This is due to the memory-minimizing property of spectral methods: for a given level of accuracy, they require the fewest number of parameters to represent a function \cite{boyd_chebyshev_2000}.
Because the preconditioner is sparse, the memory footprint of the ultraspherical spectral method is linear in the number of parameters, just like the finite difference method.
Therefore, for the same required accuracy, a lower number of gridpoints and therefore lower memory footprint is required for the spectral method when compared with finite difference.
Another advantage of the ultraspherical method is that one can trivially obtain an error estimate directly from the computed solution using the Chebyshev truncation error bound \cite{boyd_chebyshev_2000}.
For the finite difference method, the most practical way to obtain a meaningful error bound would be to compute the solution at the next finest discretization and compare the error.

\subsection{Impact of Matsubara sum method}

Figure \ref{fig:individual}c shows the performance of five methods for evaluating the Matsubara sums in the self-consistency equation.
Both the sparse sampling method based on \texttt{SparseIR.jl} and the Monien quadrature methods have orders of magnitude higher accuracy than the conventional \texttt{truncate} method for the same runtime.
If we extrapolate the asymptotic behavior of the \texttt{truncate} method ($\textrm{error}\sim\textrm{runtime}^{-1}$), achieving a relative error of $10^{-8}$ would take on the order of $10^5$ seconds (a little over 1 day), whereas both \texttt{monien} and \texttt{monienfrac} obtains the same accuracy in less than 1 second.
Even for relative error around $10^{-4}$, the Monien methods are about two orders of magnitude faster than the \texttt{truncate} method.
Of the three Monien quadrature methods, the \texttt{monieneven} method has the worst asymptotic performance because it is unable to capture the asymptotic behavior of the Matsubara summand in equilibrium.
We can see why this is by inspecting the summand.
When there is no pair-breaking due to supercurrent (i.e. $q = \nabla\chi = 0$) and the material is homogeneous (i.e. $\nabla^2F = \nabla^2G = 0$), $F$ loses its spatial dependence and reduces to the BCS result:
\begin{equation}
     F(i\omega_n) = \frac{\Delta}{\sqrt{\Delta^2+(\hbar\omega_n)^2}}.
\end{equation}
Thus the summand in \eqref{eqn:usadel_sc} has the following behavior in the large $\omega_n$ limit:
\begin{equation}
\begin{aligned}
    \frac{\Delta}{\hbar\omega_n}-\frac{\Delta}{\sqrt{\Delta^2+(\hbar\omega_n)^2}} & \approx \frac{\Delta}{\hbar\omega_n}\left(1 - \frac{1}{1+\frac{\Delta^2}{2(\hbar\omega_n)^2}}\right) \\ & =  \frac{\Delta}{\hbar\omega_n}\left(\frac{\Delta^2}{2(\hbar\omega_n)^2+\Delta^2}\right) \\ & = O(n^{-3}).
\end{aligned}
\end{equation}
In heterogeneous material stacks where the diffusive terms $\nabla^2F$, $\nabla^2G$ are non-zero, the summand still exhibits $O(n^{-3})$ convergence at the vacuum interface when $q=\nabla\chi=0$.
This causes the \texttt{monieneven} ($b=2$) method to underperform relative to the more general \texttt{monien} ($b=1$) and \texttt{monienfrac} ($b=\frac{1}{2}$); polynomials in integer powers of $n^{-2}$ cannot easily approximate a function that is $O(n^{-3})$.

Of the two better-performing choices of $b$, \texttt{monien} ($b=1$) is best for lower accuracy solutions, while \texttt{monienfrac} ($b=\frac{1}{2}$) performed the best below a relative error around $10^{-8}$ for this particular stackup and temperature.
This can be seen in Fig.\ \ref{fig:individual}c.
This is due to the fact that an $n$-point Gaussian quadrature is exact for polynomials up to degree $2n-1$, so twice as many points are needed for $b=\frac{1}{2}$ as compared with $b=1$ \cite{Gautschi_2004}.
To accurately represent the $O(n^{-3})$ Matsubara summand with $b=\frac{1}{2}$, a higher-degree polynomial is needed than with $b=1$.
This leads to the faster initial convergence of the \texttt{monien} method over the \texttt{monienfrac} method.
The plateau in convergence that occurs around a relative error of $10^{-8}$ occurs due to interaction of the boundary conditions with the self-consistency equation, as discussed in Appendix \ref{app:temperature_convergence}.

The sparse sampling method based on \texttt{SparseIR.jl} generally performs better than the \texttt{monieneven} method when high accuracy is desired, particularly at lower temperatures.
The sparse sampling method does not outperform either the \texttt{monien} or \texttt{monienfrac} methods, only matching their performance for low-accuracy solutions at low reduced temperatures.
When factoring in the setup time (which is not included in this benchmark), the Monien methods are much faster than the sparse sampling method (see appendix \ref{app:quadrature_precomputation}).
For this reason, the Monien method is preferable to the sparse sampling method when working in the weak-coupling limit where the superconducting gap is constant $\Delta(\omega)=\Delta$.
The exponentially-pruned Matsubara frequency approach based on EPW did not provide an appreciable benefit over the truncation method, and thus was not shown.

\begin{figure}
    \includegraphics{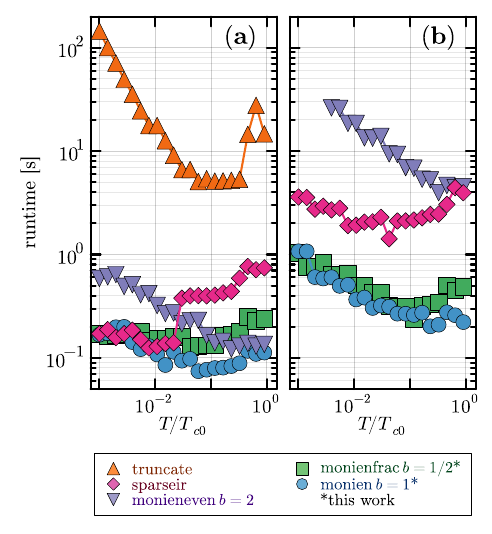}
    \caption{
    Minimum runtime to achieve relative error below $10^{-4}$ (a) or $10^{-8}$ (b) as a function of temperature for different imaginary axis techniques on the same SS$^{\prime}$ stackup benchmarked in Fig.\ \ref{fig:individual}.
    In (a), all of the advanced techniques have improved performance over the \texttt{truncate} method, with the \texttt{monien} ($b=1$) method performing the best across all temperatures.
    In (b), the \texttt{truncate} solution takes too long to benchmark at this level of accuracy and is excluded.
    \texttt{monien} ($b=1$) slightly outperforms the \texttt{monienfrac} ($b=\frac{1}{2}$) method, both of which perform substantially better than the sparse sampling based on \texttt{SparseIR.jl} and the \texttt{monieneven} ($b=2$) methods.
    }
    \label{fig:temp_quadrature}
\end{figure}
\subsection{Temperature dependence of numerical performance}

Figure \ref{fig:temp_quadrature} shows the minimum runtime required to achieve a specified level of accuracy as a function of temperature for various techniques used for evaluating the Matsubara sum in the self-consistency equation.
Figure \ref{fig:temp_quadrature}a shows a clear improvement by two orders of magnitude when using the \texttt{monien} ($b=1$) or \texttt{monienfrac} ($b=\frac{1}{2}$) methods over the conventional \texttt{truncate} method.
Compared to the \texttt{monieneven} ($b=2$) and sparse sampling methods, the more general Monien quadrature techniques perform better overall, but the \texttt{monienfrac} method is worse than the \texttt{monieneven} method for higher temperature ranges.
When more accurate results are required (e.g. relative error better than $10^{-8}$), the more general Monien quadrature methods outperform \texttt{monieneven} by about an order of magnitude and sparse sampling by a factor of two or three, as shown in Fig.\ \ref{fig:temp_quadrature}b.

\subsection{High-transparency SIS junction model of polycrystalline superconductors}

In this section, we use the solver to make predictions of the temperature dependent switching current of superconducting wires based on a microscopic model of the film structure.
We model amorphous MoSi as a bulk superconductor (0D), and polycrystalline NbN as a high-transparency superconductor-insulator-superconductor (SIS) junction using the Tanaka-Nazarov boundary conditions.
Although there is not actually an insulator between the grains in the NbN, we can use the same delta-function scattering potential model of a thin insulating barrier to model the scattering of electrons off the grain boundaries.
To compare with experiment, we use data on MoSi from \cite{salvoni_demonstration_2021} and NbN from \cite{clem_ab_gl_1987}.
We also compare the data and solution of the Usadel equation in these cases with existing analytical approximations due to Ambegaokar and Baratoff, Bardeen, and Clem \cite{clem_ab_gl_1987}.

\begin{figure}
    \includegraphics{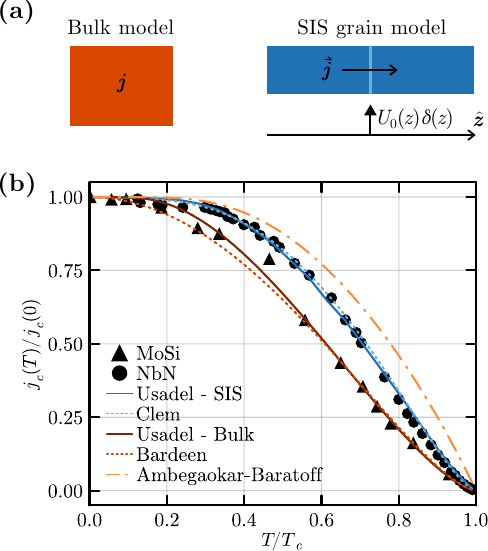}
    \caption{
        Effect of boundary transparency on temperature-dependent switching current.
        (a) Sketches of 0D bulk and 1D superconductor-insulator-superconductor (SIS) models.
        (b) Comparison of various fitting functions for critical current density vs. temperature with experimental data for MoSi \cite{salvoni_demonstration_2021} and NbN \cite{clem_ab_gl_1987}.
        The red dotted line shows the Bardeen approximation $j_c(t)\propto(1-t^2)^{3/2}$ is in close agreement with the bulk (0D) depairing current computed from the Usadel equation (solid red line).
        The Ambegaokar-Baratoff approximation for the maximum DC Josephson current $j_c(T) \propto \Delta(T)\tanh(\Delta(T)/2k_BT)$ consistently overestimates $j_c$ of both the MoSi and NbN wires.
        Clem's model \cite{clem_ab_gl_1987} (blue dotted line) provides an accurate approximation for the critical current of the NbN wire.
        The critical current of a 1D SIS junction with a delta function scattering potential having strength $U_0= 5\,\textrm{eV}\cdot\textrm{nm}$ ($Z = 8.7$) is numerically computed from the Usadel equation (solid blue line), and is in close agreement with Clem's model as well as the experimental data for NbN.
    }
    \label{fig:clemfig}
\end{figure}

The results of these comparisons are shown in Fig.\ \ref{fig:clemfig}, which plots the zero-temperature-normalized switching current as a function of temperature.
For amorphous materials like MoSi, the critical current of wires is accurately approximated by Bardeen's formula $j_c(t)\propto(1-t^2)^{3/2}$.
We compare Bardeen's formula with numerically-computed solutions to the Usadel equation in the bulk (0D) limit, where all spatial gradients are zero.
Current is introduced through the phase gradient $\partial_x\chi$.
As expected, Bardeen's formula closely reproduces the bulk depairing current due to order parameter suppression, with small deviations of a few percent at lower reduced temperatures.
In polycrystalline superconductors such as NbN, the experimentally measured critical current of wires is due to both current-induced order parameter suppression (a bulk or 0D effect), as well as a maximum tunneling current between the grains in the superconductor above which vortices or phase slips can nucleate \cite{clem_ab_gl_1987}.
Thus, neither the Ambegaokar-Baratoff or Bardeen models alone can accurately predict the temperature dependent switching current of NbN wires.
We numerically predict the depairing current as a function of temperature for an SIS junction with a delta function scattering potential $U(z)=U_0\delta(z)$ having a strength of $U_0 = 5\,\textrm{eV}\cdot\textrm{nm}$.
The S contacts are approximated as infinite-thickness reservoirs using the rational Chebyshev coordinate transformation \cite{boyd_orthogonal_1987}, with current injected by forcing the phase gradient $\partial_z\chi$ at $|z|\to\infty$.
The numerically-computed solutions are consistent with the analytical model derived from Ginzburg-Landau theory by Clem \cite{clem_ab_gl_1987}.
As expected, if we increase $U_0$ substantially (in effect, lowering the transparency of the interface between grains), the numerical solutions approach the Ambegaokar-Baratoff approximation.
The agreement with the experimental data indicates that the solver can meaningfully simulate real superconductors when given an appropriate model.

\subsection{Modeling of boundary transparency without fitting parameters}

\begin{figure}
    \includegraphics{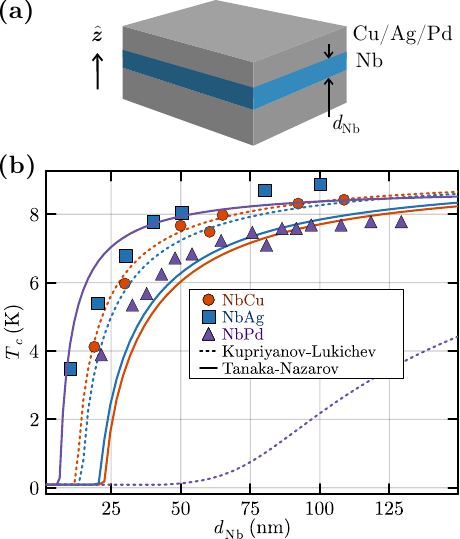}
    \caption{
    Comparison between Kupriyanov-Lukichev and Tanaka-Nazarov predictions of interfacial transparency with experimental data for trilayer critical temperature $T_c$ as a function of S thickness for various NSN trilayers.
    (a) NSN trilayer stackup. The thick N layers are either Cu, Ag, or Pd, and the S layer is Nb.
    Suppression of the $T_c$ of the structure due to quasiparticle diffusion from the N layer into the S layer depends on the boundary transparency and thickness of the S layer.
    (b) Data for {PdNbPd} trilayer \cite{cirillo_interface_2004}, {CuNbCu}, and {AgNbAg} \cite{tesauro_interface_2004} is compared with theory without treating $\gamma_{B,\text{KL}}$ or $R_b$ as a fitting parameter.
    As expected, the Kupriyanov-Lukichev theory overestimates the transparency of the NbPd interface, which has a small Fermi velocity mismatch, while showing excellent agreement with experimental data for both NbAg and NbCu interface transparency.
    The Tanaka-Nazarov theory underestimates the transparency of the NbPd interface, while it overestimates the transparency of both the NbCu and NbAg interfaces.
    }
    \label{fig:tg_transparency}
\end{figure}

A simple measurement to study the strength of the proximity effect between two materials is to construct a normal-superconductor-normal (NSN) trilayer with thick normal metal leads ($d_N \gg \xi_c$) and measure the sample critical temperature $T_c$ as a function of the superconducting layer thickness $d_S$.
Figure \ref{fig:tg_transparency} shows experimental data for three NSN  trilayer systems using Nb as the superconductor and Pd \cite{cirillo_interface_2004}, Cu, and Ag \cite{tesauro_interface_2004} for the normal metal leads.

The Kupriyanov-Lukichev theory is typically applied to proximitized systems where the boundary transparency parameter $\gamma_{B,\text{KL}}$ is fit to experimental data and written in terms of $R_b$, an interfacial resistance.
However, it is possible to express the boundary transparency parameter $\gamma_{B,\text{KL}}$ in terms of physical properties of the two materials in contact (e.g. Fermi velocity, resistance, etc.) \cite{Kupriyanov_Lukichev_1988}.
The model used by Kupriyanov-Lukichev for transparency of a boundary at $z = 0$ can be written as \cite{Kupriyanov_Lukichev_1988}
\begin{equation}
\left[\gamma_{B,\text{KL}}\xi_c\right]G_2\partial_zG_2=\left[\frac{4\pi\sigma_2}{G_qk_{F2}^2}\left\langle\frac{x_2D}{1-D}\right\rangle^{-1}\right]G_2\partial_zG_2,
\label{eqn:kl}
\end{equation}
where $x_2=\cos\phi_2$, $G_2$ is the normal Green's function on the $z>0$ side of the boundary, and $D(\phi_1,\phi_2)=T(\phi_1,\phi_2)$ is the boundary transparency model from Zaitsev  for an electron incident on a step plus delta potential \cite{Zaitsev_1984} --- see Eq.\ \eqref{eqn:zaitsev_T} --- and the angle brackets $\langle\rangle$ denote angular averaging over the Fermi surface, only including angles allowed by momentum conservation.

Because the Kupriyanov-Lukichev boundary conditions are a limiting case of the Tanaka-Nazarov theory where the transparency is low ($\gamma_{B,\text{KL}} \gg 1$) \cite{kokkeler_full_2025}, we can use our solver in the Kupriyanov-Lukichev limit by taking $Z \gg 1$ (and thus $T(\phi)\ll 1$) to simulate a barrier in the tunnel limit (we take $Z=10^6$), and rescale $\gamma_B$ appropriately to account for the difference between $\gamma_{B,\text{KL}}$ as it is used in \eqref{eqn:kl} compared with $\gamma_B$ in \eqref{eqn:tn_transparency}.

%
\begin{table}[h]
    \centering
    {\renewcommand{\arraystretch}{1.2}
    \begin{tabular}{cccccc}
         \hline
         & $T_{c,S}$ & $v_{F,S}$ & $\rho_{S}$ & $v_{F,N}$ & $\rho_{N}$ \\
         & (K) & ($\rm{cm}\cdot\rm{s}^{-1}$) & ($\upmu\Omega\cdot\rm{cm}$) & ($\rm{cm}\cdot\rm{s}^{-1}$) & ($\upmu\Omega\cdot\rm{cm}$) \\
        \hline
         NbCu \cite{cirillo_interface_2004} & 9.2 & $2.73\times10^7$ & 3.6 & $1.57\times10^8$ & 1.3\\
         NbAg \cite{tesauro_interface_2004} & 9.2 & $2.73\times10^7$ & 7.3 & $1.39\times10^8$ & 4\\
         NbPd \cite{cirillo_interface_2004} & 8.8 & $2.73\times10^7$ & 2.5 & $2.0\times10^7$ & 5\\
         \hline
    \end{tabular}}
    \caption{Material parameters used for modeling of boundary transparency in NSN trilayers shown in Fig.\ \ref{fig:tg_transparency}.}
    \label{tab:nsn_inputs}
\end{table}

As input to the two models, we used the experimental data summarized in Table \ref{tab:nsn_inputs}.
As seen in Fig.\ \ref{fig:tg_transparency}, the Kupriyanov-Lukichev model provides excellent agreement for NbCu and NbAg interfaces, which have a large Fermi velocity mismatch and thus a low boundary transparency --- precisely in the regime where this model is valid.
However, for NbPd, the interfacial transparency is grossly overestimated due to the similarity in Fermi velocities of the two materials.
This results in a significant underestimate of the critical thickness of Nb required to sustain a superconducting state in PdNbPd trilayers.

In general, Tanaka-Nazarov provides a more balanced estimation of the transparency, slightly overestimating the transparency of the NbCu and NbAg interfaces and underestimating the transparency of the NbPd interface.

\section{Conclusion}


As shown in Fig.\ \ref{fig:combined}, the techniques presented in this work can provide a considerable improvement in runtime over the techniques conventionally used in the literature: when combined, solver runtime is reduced by two or more orders of magnitude over conventional techniques.
The methods discussed in this work to solve the Usadel equation in one dimension have been implemented in an open-source Julia package \cite{foster_usadel_jl}.
All of the techniques discussed in this work would be straightforward to integrate into existing quasiclassical solver frameworks, particularly the Monien quadrature method.
For example, adding the \texttt{monien} ($b=1$) quadrature to the open-source solver of \cite{Virtanen_2024} would be a trivial application of this work.

There are some limitations to solving the Usadel equation in a single dimension: for example, modeling of vortices or finite-width superconducting strips may be difficult.
However, if the problem can be reformulated to have translational symmetry in two spatial dimensions (e.g. in a film), a one-dimensional solution would be equivalent to the full two- or three-dimensional one.
Furthermore, we have shown that a simple one-dimensional model is effective for predicting the temperature dependence of the switching current of wires fabricated in ultrathin polycrystalline films, a process that is intrinsically two-dimensional.

Another limitation of this work is the treatment of the Usadel equation in the Matsubara formalism, where modeling of non-equilibrium effects is cumbersome.
Therefore, the speedup from the Monien quadrature (which is an imaginary-frequency technique) is only relevant for situations where quasiparticle and phonon distributions are close to their equilibrium distributions.
In order to model non-equilibrium effects in general, solutions on the real-frequency axis are preferred.
For example, the assumption of thermal equilibrium is relatively poor for the few picoseconds immediately following absorption of a $\sim$1\,eV photon by a superconducting strip carrying a current bias \cite{vodolazov_single-photon_2017,allmaras_modeling_2020,simon_ab_2025}.
In many cases of interest however, the relevant timescales may be hundreds of picoseconds to nanoseconds, or the system may otherwise be driven weakly out of equilibrium.
In these scenarios where the quasiparticle and phonon populations roughly follow equilibrium statistics, the speedup from using the Monien quadrature combined with the other techniques introduced in this work makes self-consistent time-dependent simulations practical.
This enables, for example, microscopically-accurate multiphysics simulation of superconducting devices and circuits like parametric amplifiers or long-term transient responses of detectors under weak excitation.

Although this work focuses on the Usadel theory, the same techniques for spatial discretization and evaluation of the Matsubara sum can be applied to Eilenberger theory \cite{Kogan_1985}, and the Monien quadrature technique for approximating the Matsubara sum in the self-consistency equation that was presented in this work is generalizable to weak-coupling quasiclassical superconductivity on the imaginary axis where the electron pairing is assumed to have no frequency dependence.
The low memory footprint of the ultraspherical method is attractive for solving the Eilenberger equation because the additional dimension introduced by the anisotropy with respect to $v_F$ would expand the matrix size considerably.

Beyond weak-coupling quasiclassical superconductivity, the Migdal-Eliashberg theory of electron-phonon mediated superconductivity is a very effective description of technologically relevant superconductors such as {NbN} \cite{eliashberg_interactions_1960, scalapino_strongcoupling_1965}.
Limited prior work has modeled superconductivity in real space with this frequency-dependent coupling \cite{Rammer_1987}.
The methods proposed in this work to simultaneously solve the self-consistency and diffusion equation, as well as modeling the diffusion equation with a spectral method, would improve the performance of solvers for the strong-coupling formulation of the Usadel equations.
However, due to the frequency-dependent coupling in Migdal-Eliashberg theory \cite{allen_mitrovic_theory_1983}, the assumptions required for the Monien quadrature rule no longer hold.
Thus, the most effective method for handling the Matsubara sums in the self-consistency equation would be to use the sparse sampling methods introduced by \texttt{SparseIR.jl} \cite{ Wallerberger_Badr_Hoshino_Huber_Kakizawa_Koretsune_Nagai_Nogaki_Nomoto_Mori_Otsuki_Ozaki_Plaikner_Sakurai_Vogel_Witt_Yoshimi_Shinaoka_2023}.
Recent developments in real-frequency techniques for the Migdal-Eliashberg equations may eventually obviate the need for imaginary-frequency techniques altogether \cite{simon_fast_2026}, although considerable speedups would still be necessary to compete with the performance of sparse sampling methods on the imaginary axis for self-consistent solutions.

\begin{acknowledgments}
The authors would like to thank Phillip Donald Keathley, Matteo Castellani, Adina Bechhofer, and Christoph Heil for their suggestions and feedback when preparing this manuscript.
The authors would also like to thank Eva Kogler, Daniel Khodachenko, Roman Lucrezi, Rohit Prasankumar, and Matthew Julian for helpful discussions.
The initial phase of this work started as a project for a course on numerical methods for PDEs taught by Andrew Horning.
This work was funded in part by the Defense Sciences Office (DSO) of the Defense Advanced Research Projects Agency (DARPA) (HR0011-24-9-0311).
RF acknowledges support from the Alan McWhorter Fellowship. 
AS acknowledges support from the NSF GRFP.
\end{acknowledgments}

\bibliography{apssamp}

\appendix

\section{\label{app:theta_parameterization} Trigonometric parameterization of Usadel equations}

The diffusion equation can be split into two real-valued equations:

\begin{subequations}
\label{eqn:theta_usadel}
\begin{align}
\begin{split}
    \label{eqn:theta_usadel_re}
    \hbar D\partial_z^2\Theta - \left(2\hbar\omega_n + \hbar D(\partial_z\chi)^2\cos\Theta\right)\sin\Theta& \\
    +2|\Delta|\cos(\varphi-\chi)\cos\Theta &= 0\\
\end{split}
\\
\begin{split}
    \label{eqn:theta_usadel_im}
    &\hbar D\partial_z(\sin^2\Theta\partial_z\chi) + 2|\Delta|\sin(\varphi-\chi)\sin\Theta = 0.
\end{split}
\end{align}
\end{subequations}
Dividing the self-consistency equation by $e^{i\varphi}$ and splitting into real and imaginary parts, we obtain:
\begin{subequations}
\label{eqn:theta_sc}
\begin{align}
\begin{split}
  \label{eqn:theta_sc_re}
  &|\Delta| \ln\left(\frac{T}{T_c}\right) \\
  &+ 2\pi k_BT\sum_{\omega_n > 0}^{\infty}\left(\frac{|\Delta|}{\hbar\omega_n} - \cos(\chi-\varphi)\sin\Theta\right) = 0 \\
\end{split}
\\
\begin{split}
  \label{eqn:theta_sc_im}
  \sum_{\omega_n > 0}^{\infty}\sin(\chi-\varphi)\sin\Theta = 0.
\end{split}
\end{align}
\end{subequations}
The current density can be expressed as:
\begin{equation}
j = 4\pi k_BT|e|N(0)D\sum_{\omega_n>0}^{\infty}(\partial_z\chi)\sin^2\Theta.
\end{equation}
In the trigonometric parameterization, the current conservation boundary conditions become:
\begin{subequations}
\label{eqn:theta_bc_conserve}
\begin{align}
\begin{split}
\label{eqn:theta_bc_conserve_re}
\sigma_2(\cos\delta\chi\partial_x\Theta_2 - \sin\delta\chi\sin\Theta_2\cos\Theta_2\partial_x\chi_2) & \\
- \sigma_1\partial_x\Theta_1 &= 0
\end{split}
\\
\begin{split}
\label{eqn:theta_bc_conserve_im}
\sigma_2(\sin\delta\chi\partial_x\Theta_2+\cos\delta\chi\sin\Theta_2\cos\Theta_2\partial_x\chi_2) & \\
-\sigma_1\sin\Theta_1\cos\Theta_1\partial_x\chi_1 & = 0.
\end{split}
\end{align}
\end{subequations}
The boundary transparency conditions become:
\begin{subequations}
\label{eqn:theta_bc_transparency}
\begin{align}
\begin{split}
    \label{eqn:theta_bc_transparency_re}
    (\cos\Theta_2\sin\Theta_1 - \cos\delta\chi\sin\Theta_2\cos\Theta_1)\langle \tilde I \rangle & \\
    +\gamma_B\xi_c\partial_x\Theta_1  &= 0\\
\end{split}
\\
\begin{split}
    \label{eqn:theta_bc_transparency_im}
    \gamma_B\xi_c\sin\Theta_1\partial_x\chi_1 - \sin\delta\chi\sin\Theta_2\langle \tilde I\rangle = 0,
\end{split}
\end{align}
\end{subequations}
where $\delta\chi = \chi_2 - \chi_1$. Here we have defined a new real-valued quantity $\langle\tilde I\rangle$:
\begin{equation}
    \label{eqn:tn_average}
    \langle \tilde I \rangle = \int_{-\pi/2}^{\pi/2}d\phi\cos(\phi)\frac{4T(\phi)}{4+T(\phi)(\beta-2)},
\end{equation}
where $\beta = 2G_1G_2+F_1F_2^*+F_1^*F_2=2\cos\Theta_1\cos\Theta_2+2\cos\delta\chi\sin\Theta_1\sin\Theta_2$.
We compute this integral numerically with a Gauss-Legendre quadrature, taking advantage of the symmetry of the integrand to only compute the half integral over $[0,\pi/2]$ and double the result.

When considering current flowing parallel to the interfaces between layers, we can take $\chi(z) = \varphi(z) = 0$ everywhere, since by current conservation, there must be no phase gradient along the 1D axis $z$ used in the simulation domain (since it is terminated with a vacuum interface on either end).
This eliminates \eqref{eqn:theta_sc_im}, \eqref{eqn:theta_bc_conserve_im}, and \eqref{eqn:theta_bc_transparency_im}.
Even though we substitute $\chi(z)=0$, we can still model the effect of the out-of-plane current (current flowing perpendicular to $z$ in the $xy$ plane).
The quantity $(\partial_z\chi)^2\cos\Theta$ in \eqref{eqn:theta_usadel_re} arises from $\nabla^2F$, so if there is an out-of-plane phase gradient, we can substitute the out-of-plane component as $q^2 =(\partial_x\chi)^2$ for $(\partial_z\chi)^2$ in \eqref{eqn:theta_usadel_re} \cite{Vodolazov_2023}.
This leaves us with the diffusion equation for current flowing in-plane to the interface
\begin{equation}
\begin{split}
    \hbar D\partial_z^2\Theta - \left(2\hbar\omega_n + \hbar Dq^2\cos\Theta\right)\sin\Theta& \\
    +2|\Delta|\cos\Theta &= 0.\\
\end{split}
\end{equation}
This allows for modeling of bilayer current-biased devices like microwave kinetic inductance detectors (MKIDs) or superconducting nanowire single photon detectors (SNSPDs).

\section{\label{app:discretization} Discretization of Usadel equation}
After nondimensionalizing the diffusion equation \eqref{eqn:theta_usadel} by dividing through by the energy scale $k_BT_c$, we can discretize, using the operators $\mathcal{D}_{\lambda}$, $\mathcal{S}_{\lambda}$, and $\mathcal{M}_{\lambda}[a]$ from \cite{Olver_Townsend_2013}.
The equations then take the form:
\begin{subequations}
\begin{align}
\begin{split}
    D\mathfrak{D}_2\hat\Theta &\\
 - \mathcal{S}_1\mathcal{S}_0\mathcal{F}[(2\omega_n + D(\mathcal{F}^{-1}[\mathcal{S}_0^{-1}\mathfrak{D}_1\hat\chi])^2\cos\Theta)\sin\Theta &\\
 + 2|\Delta|\cos(\varphi - \chi) \cos\Theta] &= 0
\end{split}
\\
\begin{split}
D\mathfrak{D}_1\mathcal{F}[\sin^2\Theta\mathcal{F}^{-1}[\mathcal{S}_0^{-1}\mathfrak{D}_1\hat\chi]] & \\
 + \mathcal{S}_0\mathcal{F}[2|\Delta|\sin(\varphi - \chi) \sin\Theta ] & = 0,
\end{split}
\end{align}
\end{subequations}
where $\mathcal{F}$ and $\mathcal{F}^{-1}$ are the forward and reverse Chebyshev transforms based on the \texttt{FFTW.jl}-based discrete cosine transform.
The differentiation matrices $\mathfrak{D}_{1,2}$ take on a different form depending on the coordinate transformation used to map to the problem domain:
\begin{equation}
\mathfrak{D}_2 = \begin{cases}
\frac{4}{L^2}\mathcal{D}_2
& \rm{affine}
\\
\mathcal{M}_2\left[\frac{(x-1)^4}{4L^2}\right]\mathcal{D}_2+S_1\mathcal{M}_1\left[\frac{(x-1)^3}{2L^2}\right]\mathcal{D}_1
&\rm{R.C.}
\end{cases}
\end{equation}
and
\begin{equation}
\mathfrak{D}_1 = \begin{cases}  
\frac{2}{L}\mathcal{D}_1
& \rm{affine}
\\
\pm\mathcal{M}_1\left[\frac{(x-1)^2}{2L}\right]\mathcal{D}_1
& \rm{R.C.}
\end{cases},
\end{equation}
where the affine transform for a layer of thickness $L$ is defined by $z\to\frac{L}{2}(1+x)+z_0$ and rational Chebyshev (R.C.) \cite{boyd_orthogonal_1987} is defined by $z\to\pm L\frac{1+x}{1-x}+z_0$.
We take the characteristic length-scale for the $TL_n$ rational Chebyshev polynomials to be the coherence length of the highest $T_c$ layer, $\xi_{c}$, which in nondimensionalized units corresponds to $L = 1$.
The multiplication matrices $\mathcal{M}_\lambda[a]$ operate on the $C^{(\lambda)}$ ultraspherical coefficients to achieve the same effect as multiplying by $a$ in coordinate/grid-space.
For a sufficiently well-behaved function $a(x)$, the bandwidth of $\mathcal{M}_{\lambda}[a]$ can be kept reasonably small so that $\mathfrak{D}_{\lambda}$ does not become dense.
In these cases we are considering, the function $(x-1)^4$ requires just 5 Chebyshev $T$ ($C^{(0)}$) coefficients, so the bandwidth of $\mathfrak{D}_{1,2}$ is 6.
We construct the multiplication matrices using the technique described by Olver and Townsend \cite{Olver_Townsend_2013} (cf. sec. 3.1).

\section{Implementation of Monien quadrature}
\label{app:monien}
The original scheme for approximating infinite sums with a quadrature rule proposed in \cite{Monien_2009} and used in \cite{Virtanen_2024} fixes $b=2$ (and $a=2$), which provides high accuracy for summands of the form
\begin{equation}
    f(n) = \sum_{k\geq 0}a_k n^{-2k-2}.
\end{equation}
However, the self-consistency equation \eqref{eqn:usadel_sc} contains a Matsubara sum for which the summand goes as $O(\omega_n^{-3})=O(n^{-3})$ far away from the interface when $q = \nabla\chi=0$. 
This limits the accuracy of the original scheme, which only performs well for summands that have an expansion in even powers of $1/\omega_n$.
The method described in \cite{Monien_2016} is more general.
By fixing $a=2$ and $b=1$, the quadrature rule is able to to accurately approximate summands of the form
\begin{equation}
    f(n) = \sum_{k \geq 0}\hat{f}_k n^{-k-1},
\end{equation}
such as those in the self-consistency equation.
Note that if the function $f$ for which we want to compute a sum satisfies the properties of the original quadrature rule with $a=b=2$, the more general rule with $b=1$ is dispreferred because it requires more terms to achieve the same accuracy.

In the case of $a=b=2$, the moments of the associated measure have a closed form in terms of Bernoulli numbers.
This allows the coefficients of the discrete orthogonal polynomials to be determined analytically in closed form, enabling the use of a Golub-Welsh algorithm for computing the quadrature weights and abscissae \cite{Winkler_2002}.
In the general case for arbitrary $a$ and $b$ (with $a+b>1, b>0$), however, the coefficients of the orthogonal polynomials do not have a closed form, so a different method must be used.
Attempting to numerically solve for the coefficients using the Hankel determinant results in an extremely ill-conditioned system, limiting the number of weights and abscissae that can feasibly be computed to an impractically small number.
We therefore follow the approach used by the computer algebra system Pari/GP \cite{PARI2}, where we compute the quadrature abscissae and weights from the poles and residues of the Pad\'e approximant of the moment generating function $\Phi(z)$\cite{Monien_2009,Baker_1975}:
\begin{equation}
\begin{aligned}
    \Phi(z) = \sum_{k \geq 0}\zeta(a + bk)z^k.
\end{aligned}
\end{equation}
First, we compute the moments $\zeta(a+bk)$ to high accuracy using algorithm 4.7.1 of \cite{johansson_fast_2014}.
For non-integer $a$ and $b$, we actually violate the assumptions of the technique in \cite{johansson_fast_2014}, but in practice the results are sufficiently accurate.
Without using this specialized fast method for zeta function evaluation, the quadrature rule setup time would be dominated by this step.

After computing the moments, we determine the continued fraction expansion of $\Phi(z)$ using a quotient-difference algorithm \cite{McCabe_1983}, from which we can recursively construct its Pad\'e approximant $P(z)/Q(z)\approx\Phi(z)$.
Because the quotient-difference algorithm is somewhat ill-conditioned, this process (as well as the moment-generation) is performed with arbitrary precision arithmetic with a working precision that is linear in the desired number of quadrature points.
The abscissae $x_k$ are calculated from the poles of $\Phi(z)$: $x_k^b = z_k$ where $z_k$ are the real roots of the denominator $Q(z)$, computed with a Newton method.
The weights $w_k$ are related to the residues, computed with $w_k=-z_k^{a/b-2}P(z_k)/Q'(z_k)$  \cite{Gautschi_2004}.

\begin{figure}
    \centering
    \includegraphics{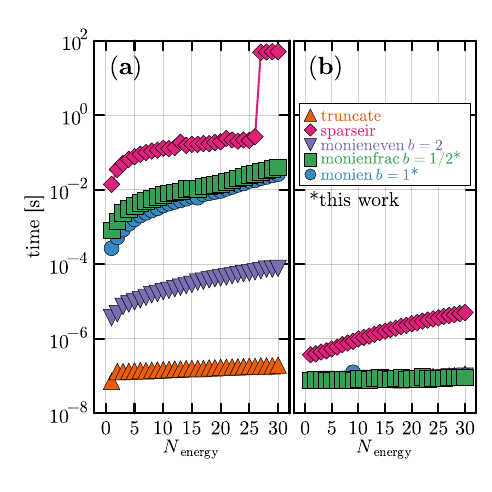}
    \caption{
     (a) Setup time vs. number of quadrature points ($N_{\rm energy}$).
     The setup time is small enough to ignore for all methods except \texttt{SparseIR.jl} at very high precision where it switches to arbitrary-precision arithmetic.
     (b) Time to apply quadrature rule once to a random input.
     The naive truncation and Monien methods all have essentially the same runtime.
     The application time is slightly higher for the \texttt{SparseIR.jl} method, however this makes negligible difference in the overall runtime for the solver, since the evaluation of the diffusion equation takes longer.
     }
    \label{fig:quadrature_precomputation}
\end{figure}

\section{\label{app:quadrature_precomputation} Runtime for setting up various imaginary-axis techniques}

As shown in Fig.\ \ref{fig:quadrature_precomputation}a, the setup time for the various quadrature methods is negligible, except for the \texttt{SparseIR.jl} method at very high precision.
The jump in runtime for higher-precision in \texttt{SparseIR.jl} is due to a switchover to using arbitrary-precision arithmetic.
As discussed in Appendix \ref{app:monien}, the precomputation of weights and abscissae for the Monien quadrature when considering  cases other than $b=2$ already uses arbitrary-precision arithmetic due to the ill-conditioned nature of some substeps used in the algorithm.
For this reason, no such jump is observed in the runtime for the \texttt{monienfrac} method ($b=\frac{1}{2}$).
The setup time for the \texttt{monieneven} method ($b=2$) is lower than the other Monien method due to the fact that the recurrence relation for the orthogonal polynomials generated by $\zeta(2n),n\geq 1$ is known in closed form \cite{Monien_2009}.
This enables the use of the standard Golub-Welsch algorithm for computing the weights and abscissae from a Jacobi matrix constructed from the orthogonal polynomial coefficients \cite{Winkler_2002}.

For all four imaginary-axis techniques shown in Fig.\ \ref{fig:quadrature_precomputation}b, the application time is negligible compared to the overall runtime for the solver, due to the cost of evaluating the diffusion equation at each energy $\omega_n$.
Thus, the main benefit of using one imaginary-axis technique over another generally does not come from reducing the runtime of the application time of the technique for a fixed number of frequencies $\omega_n$.
Instead, the improvement comes from reducing the required number of values of $\omega_n$ at which the diffusion equation must be solved to reach the desired level of accuracy.

\begin{figure}
    \includegraphics{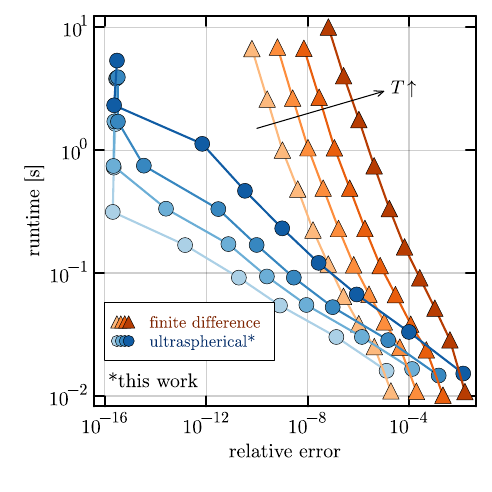}
    \caption{
    Effect of temperature on accuracy of spatial discretization while holding $N_{\rm energy}$ constant.
    The reduced temperature is swept over $t = T/T_c \in \{0.001, 0.01, 0.1, 0.5\}$, with the lightest color corresponding to $t = 0.001$ and the darkest to $t = 0.5$.
    Higher temperatures result in sampling at larger Matsubara frequencies $\omega_n$, requiring a finer grid and thus worsening solver performance by sampling closer to the boundary.
    }
    \label{fig:temp_discretization}
\end{figure}

\begin{figure*}
    \includegraphics{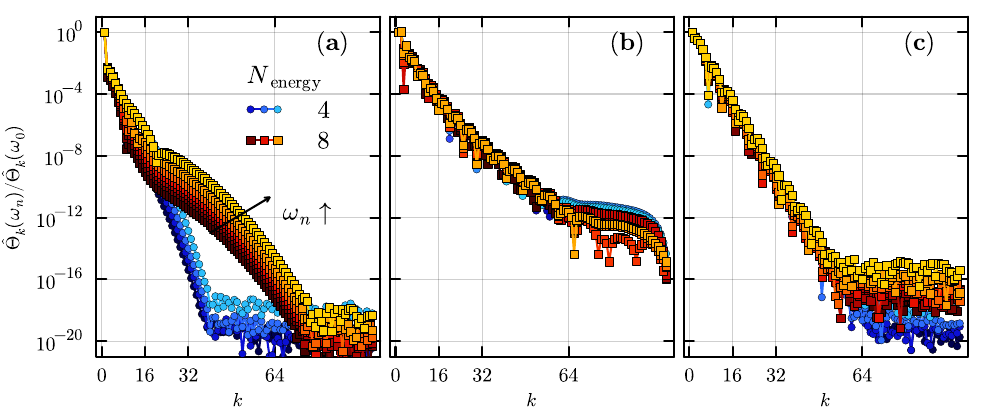}
    \caption{
    Magnitude of Chebyshev coefficients for various structures when solving with different sampling along the imaginary frequency axis.
    Here the \texttt{monienfrac} quadrature method is used, however the same qualitative behavior is observed regardless of the technique used for approximating the Matsubara sum in the self-consistency equation, provided a large enough $\omega_n$ is sampled.
    (a) Chebyshev coefficients for solutions with $N_{\rm energy} = 4$ and $N_{\rm energy} = 8$ using the same SS$^{\prime}$ structure as was benchmarked in Fig.\ \ref{fig:individual}.
    The Matsubara frequencies shown range from $\omega_n = 0.31\,k_BT_c$ to $\omega_n=140\,k_BT_{\mathrm{c1}}$.
    Note that when solving with a larger $N_{\rm energy}$ (and thus sampling larger $\omega_n$), the convergence behavior of the Chebyshev coefficients across all Matsubara frequencies is worsened.
    (b) Coefficients of solutions to the Usadel in polar coordinates using the rational Chebyshev coordinate mapping from $x\in[-1,1] \to r\in[0,\infty)$.
    Unlike in (a), the rate of convergence of coefficients does not have a dependence on $\omega_n$ or $N_{\rm energy}$.
    (c) Coefficients of solutions for an idealized proximitized system, where an infinite-conductivity $N$ reservoir is brought in perfect contact with the S layer: that is, homogeneous Dirichlet conditions at $z = 0$, and homogeneous Neumann conditions at $z = d$. Again, like in (b), the rate of convergence of coefficients does not have an $\omega_n$ dependence.
    There is a very small degradation in dynamic range of the Chebyshev coefficients when increasing $N_{\rm energy}$, however the rate of convergence and number of coefficients required to accurately resolve the solution does not change.
    }
    \label{fig:chebyshev_convergence}
\end{figure*}
\section{\label{app:temperature_convergence} Convergence of Chebyshev $T_n$ coefficients at higher Matsubara frequencies}
Typically with imaginary axis methods, one expects degraded numerical performance at lower reduced temperatures, due to the fact that the Matsubara points are more closely spaced, thus necessitating more points to span the same range of frequencies.
However, when using the Monien quadrature method, we actually observed the opposite behavior, as shown in Fig.\ \ref{fig:temp_discretization}.
This is due to the incompatibility of the boundary conditions with the quasiclassical self-consistency equation.
See appendix B.3 of \cite{grein_inverse_2013} for a more detailed discussion of why this phenomenon occurs.
For a boundary at $z=0$, precisely at the left ($z=0^-$) and right side ($z=0^+$) of the boundary, the Matsubara sum in the self-consistency equation diverges.
When we increase the reduced temperature while holding $N_{\rm energy}$ fixed, we sample larger Matsubara frequencies, so this divergence becomes more evident.
Fortunately, our choice of using Chebyshev nodes of the first kind for collocation points allows us to not enforce the self-consistency equation directly at the boundary, only at a distance $\epsilon$ away from it, so we do not have to directly evaluate this divergent sum.
However, the closer one samples to the boundary, the more slowly the sum converges, and the more pronounced this problem is.
Note that this occurs regardless of whether Kupriyanov-Lukichev or Tanaka-Nazarov boundary conditions are used, and is a fundamental problem with the quasiclassical theory of superconductivity in heterostructures.

To more clearly illustrate this phenomenon, we simulated three different stackups, where one of the stackups uses the quasiclassical boundary conditions and the other two use boundary conditions that can be satisfied without violating the self-consistency equation.
These three scenarios are shown in Fig.\ \ref{fig:chebyshev_convergence}, which plots the magnitude (in log scale) of the Chebyshev coefficients for two choices of $N_{\rm energy}$.
In Fig.\ \ref{fig:chebyshev_convergence}a, the accuracy of solutions for an SS$^{\prime}$ structure with Tanaka Nazarov boundary conditions exhibit degraded performance when increasing the number of imaginary axis quadrature points.
When instead of a bilayer structure, a vortex solution is modeled in rotationally-symmetric polar coordinates with a homogeneous Dirichlet condition at the origin, $F(r=0)=0$, the convergence of Chebyshev coefficients does not depend on the choice of $N_{\rm energy}$ and has little-to-no dependence on $\omega_n$ as shown in Fig.\ \ref{fig:chebyshev_convergence}b.
Similarly, as shown in Fig.\ \ref{fig:chebyshev_convergence}c, for a proximitized system of an S layer in perfect contact with an infinite-conductivity N reservoir (homogeneous Dirichlet condition enforcing $F = 0$ at the interface), the convergence of the coefficients does not depend on the choice of $N_{\rm energy}$ and has no dependence on $\omega_n$.

\end{document}